\documentclass[letter]{aa}

\usepackage{graphicx}
\usepackage{txfonts}
\usepackage{amsmath}
\usepackage{hyperref}
\hypersetup{colorlinks=true, citecolor=blue, linkcolor=blue, urlcolor=blue, breaklinks=true}

\usepackage{natbib}
\usepackage{orcidlink}
\newcommand{\orcit}[1]{\,\orcidlink{#1}}

\bibpunct{(}{)}{;}{a}{}{,}

\newcommand{\Mjup}{M_\mathrm{Jup}}
\newcommand{\Rjup}{R_\mathrm{Jup}}
\newcommand{\Rearth}{R_\oplus}
\newcommand{\Msun}{M_\odot}
\newcommand{\Rsun}{R_\odot}
\newcommand{\GA}{Gaia-15\,A}
\newcommand{\GB}{Gaia-15\,B}
\newcommand{\GAb}{Gaia-15\,A\,b}
\newcommand{\GBb}{Gaia-15\,B\,b}
\newcommand{\kms}{km\,s$^{-1}$}

\begin{document}

   \title{Gaia-15: A wide binary with a transiting brown dwarf and a transiting sub-Saturn candidate found with Gaia DR4 astrometry and TESS}
   \titlerunning{A wide binary with a transiting brown dwarf and a transiting sub-Saturn candidate}

   \author{Luis Thomas\orcit{0009-0006-1571-0306}\inst{1}\corrauth{luis.thomas@unige.ch}
   \and Monika Lendl\orcit{0000-0001-9699-1459}\inst{1} \and Damien S\'egransan\orcit{0000-0003-2355-8034}\inst{1}}
   \institute{Observatoire de Genève, Département d'Astronomie, Université de Genève, Chemin Pegasi 51b, 1290 Versoix, Switzerland}

   \date{Received ...; accepted ...}

  \abstract{Transiting brown dwarfs with measured masses, radii, and ages are benchmarks for substellar evolution models. This is particularly true for objects on longer orbits, which are little affected by irradiation from their host star. In this Letter, we report the discovery of \GBb{} (Gaia-BDASOI-00386, TIC\,339573920\,b), a mildly irradiated brown dwarf on a 74.16-day orbit around a K dwarf. The object was first identified from Gaia DR4 astrometry, and subsequently found to transit in archival TESS photometry on two occasions. A joint fit of the Gaia DR4 epoch astrometry, the Gaia RVS epoch radial velocities, and both TESS transits reveals a $51.1 \pm 3.1\,\Mjup$ brown dwarf with a radius of $0.98 \pm 0.06\,\Rjup$. Its host, \GB, is the secondary component of a wide stellar binary with the G dwarf \GA{} at a projected separation of 5200\,au. A 13.5-day photometric modulation of the primary, inferred from Gaia DR4 photometry, suggests a gyrochronological age of $1.4 \pm 0.4$\,Gyr. At this age, the measured radius lies about 1.7$\sigma$ above cloud-free evolution models but agrees with cloudy ones. \GA{} itself hosts a planet candidate, identified from a single 4.1\,ppt transit in TESS photometry. This corresponds to a $5.9 \pm 0.4\,\Rearth$ sub-Saturn, most likely on a 30--120-day orbit. Statistical validation with TRICERATOPS lends a high credibility (98\,\%) to a planetary nature of the signal. These objects stand out as the first binary system in which one star hosts a transiting brown dwarf and the other a transiting planet candidate.}

   \keywords{brown dwarfs -- binaries: visual -- planets and satellites: detection -- techniques: photometric -- astrometry}

   \maketitle
   \nolinenumbers

\section{Introduction}
Brown dwarfs (BDs) are substellar objects that occupy the transitional regime between giant planets and low mass stars beyond the deuterium burning limit but below the hydrogen burning minimum mass \citep{Baraffe2002,Spiegel2011}. They are rare as close companions to Solar-type stars, of which fewer than one percent host a companion of 13--80\,$\Mjup$ within a few au \citep{Grether2006}. This brown dwarf desert is most pronounced at masses between 15 and 35\,$\Mjup$, where a transition in host metallicity at $23.1 \pm 1.2\,\Mjup$ separates giant planets, found around metal-rich stars, from BDs, found around stars of solar metallicity \citep{GaiaDR4Segransan2026}. Only about 70 transiting BDs are known \citep{Hewitt2026}, however these objects are invaluable in constraining BD evolutionary models as their masses and radii can both be measured \citep{Carmichael2023, Subjak2026}. Most transiting BDs orbit within ten days of their host stars, where irradiation can inflate their radii, complicating interior modelling \citep{Mukherjee2026}. Still, even when irradiation is taken into account, many transiting BDs are larger than evolution models predict \citep{Mehrotra2026, Beatty2026, Hewitt2026}.

The fourth data release of the Gaia space mission \citep{GaiaCollaboration2016} (DR4) marks a turning point in the search for BDs \citep{GaiaDR4Brown2026}. DR4 not only provided astrometric orbits for millions of binaries, it also released epoch astrometry and radial velocities (RVs) \citep{Sahlmann2026, GaiaDR4Segransan2026,Blomme2026}. Epoch astrometry reveals the full orbital architecture of a system, including its inclination, which allows one to predict the transit probability and the transit windows. 
Transits of astrometrically-detected systems are expected to be rare since transit probabilities plummet at periods larger than $\sim$tens of days, where astrometry is more sensitive. Nevertheless, any such object will be of significant interest as their masses, radii and also their 3D orbital arrangement are uniquely determined. 

In this Letter, we report the discovery of \GBb{} (Gaia-BDASOI-00386), a BD detected from Gaia DR4 astrometry and found to transit in archival TESS data. Its K-dwarf host, \GB, is the secondary of a wide binary with the G dwarf \GA. Remarkably, the primary itself hosts a transiting sub-Saturn candidate, \GAb. This makes the system a rare example of a binary in which both stars host substellar companions, an interesting configuration from a planet formation perspective. They are of particular interest because the two stars formed from the same cloud and share their age and composition, so that differences between their companions trace how each system formed and evolved. About ten such binaries are known \citep[e.g.,][]{Desidera2014, NeveuVanMalle2014}, and only one system, HD\,41004, hosts a planet around one star and a BD around the other \citep{Santos2002, Zucker2004}. In the following we refer to the G dwarf TIC\,339573918 (Gaia DR4 3727589231297376128) as \GA{}, and the K dwarf TIC\,339573920 (Gaia DR4 3727609748355971584) as \GB{}.

\section{Observations}
\label{sec:obs}
\subsection{Gaia DR4}
Gaia DR4 lists an astrometric orbit for \GB{} with a period of $74.02 \pm 0.14$\,d, an eccentricity of $0.27 \pm 0.12$, a photocenter semi-major axis of $a_0 = 0.185 \pm 0.010$\,mas, and an inclination of $84 \pm 4^\circ$. The solution is based on 44 along-scan field-of-view transits between 2014 and 2020, with a median uncertainty of 0.030\,mas 
\citep{GaiaDR4Segransan2026}. The measured mass for the brown dwarf is $52\,\Mjup$ assuming that the companion contributes no light. From its position in the colour-magnitude diagram relative to the main sequence, \citet{GaiaDR4Segransan2026} estimate a probability of 0.995 that the companion is indeed dark. Additionally, the 27 RVs of \GB{} 
show a semi-amplitude of $3.17 \pm 1.18$\,\kms, in agreement with the $3.2 \pm 0.2$\,\kms\ predicted from the astrometric solution. We also checked the complementary Gaia DR4 tables for potential contaminants and found none. The measured orbital inclination and orientation result in a transit probability of 9\,\% and predict the times of conjunction to within $\pm$4.0\,d in TESS Sector 50 (2022) and $\pm$2.9\,d in Sector 23 (2020) (both at 68\,\%). The available Gaia RVs resolve the degeneracy between inferior and superior conjunction (transit vs. occultation).

\subsection{TESS photometry} 
\label{sec:tess}
The Transiting Exoplanet Survey Satellite \citep[TESS;][]{Ricker2015} observed both stars in Sectors 23 (2020) and 50 (2022) with cadences of 1800\,s, 600\,s, and 120\,s. The two stars are only 2.2 TESS pixels apart but have a flux ratio of 4.7, leading to significant contamination in aperture photometry. 
The blended Quick Look Pipeline \citep[QLP;][]{Huang2020} light curve of \GB{} shows a deep event in Sector 50, 0.4$\sigma$ from the time of conjunction predicted by the Gaia astrometry and RVs, and a shallower event 11.4 days later 
(Fig.~\ref{fig:fulllc}).
We investigated the two events with pixel difference imaging and found that the deep transit happens on \GB{} while the shallower transit is centered on \GA{} (Fig.~\ref{fig:vetting}). 
To extract separate light curves of the two stars, we used \texttt{TGLC} \citep{Han2023}, which fits TESSCut images \citep{Brasseur2019} with an empirical PSF assuming Gaia DR3 source positions and magnitudes and then creates decontaminated light curves for each target by modeling and subtracting contaminant fluxes. \texttt{TGLC} produces PSF photometry as well as aperture photometry; we used the PSF photometry of \GB, which is less affected by contamination from the brighter contaminant \GA, and aperture photometry of \GA, which optimises SNR. The TGLC light curves clearly place the deep event on \GB{} and the shallow event on \GA{} (see Fig.~\ref{fig:fulllc}).
Sector 23 also covers a transit window of \GBb, however the transit falls into a data gap in the light curve provided by the Science Processing Operations Center \citep[SPOC;][]{Jenkins2016,Caldwell2020}. Instead, QLP and TGLC light curves do show the predicted event with a matching depth and duration, confirming the repeated transit signal (see Appendix~\ref{app:vetting}).

\section{Stellar parameters and age} 
\label{sec:star}

We derived the parameters of both stars using SED and isochrone fitting (Table~\ref{tab:stars}, Appendix~\ref{app:stars}). The effective temperature, radius, and luminosity were derived from SED fits with \texttt{ARIADNE} \citep{Vines2022}, and the mass from MIST isochrones \citep{Choi2016}, accounting for systematic model uncertainties \citep{Tayar2022}. \GB{} is a K6--7 dwarf with $M_\mathrm{B} = 0.694 \pm 0.035\,\Msun$ and $R_\mathrm{B} = 0.653 \pm 0.033\,\Rsun$, and \GA{} is a G9 dwarf with $M_\mathrm{A} = 0.930 \pm 0.051\,\Msun$ and $R_\mathrm{A} = 0.847 \pm 0.037\,\Rsun$. Since the two stars are coeval, we estimated the age of the system from \GA. Its Gaia DR4 epoch photometry shows a 13.5-day modulation in all three Gaia bands, with an amplitude that decreases from BP to RP as expected for starspots. With this rotation period, gyrochronology gives $1.4 \pm 0.4$\,Gyr \citep{Bouma2023} (see Appendix~\ref{app:stars}). 

\section{Joint orbit and transit fit}
\label{sec:fit}

We jointly modelled the Gaia epoch astrometry, the RVS epoch RVs, and the TESS TGLC light curves of both transits with a single Keplerian. To do so, we combined \texttt{kepmodel} \citep{Delisle2022}\footnote{\url{https://gitlab.unige.ch/delisle/kepmodel}}, which models astrometry and RVs, with the \texttt{batman} transit model \citep{Kreidberg2015}. A fit of the Gaia data alone reproduces the DR4 orbit.

\begin{figure*}
\centering
\includegraphics[width=\textwidth]{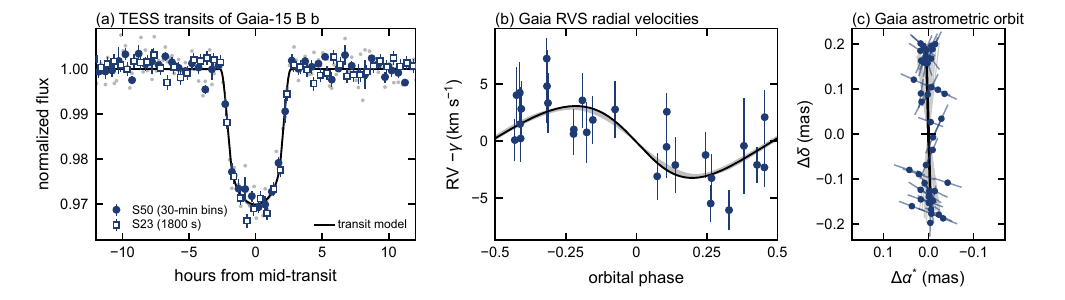}
\caption{Joint fit of \GBb. (a): Phase-folded TESS transits (TGLC photometry of \GB), with the highest-posterior transit model and its 68\,\% range (gray). (b): Gaia RVS epoch RVs against orbital phase. (c): Gaia astrometric orbit of \GB{} on the sky (east to the left; posterior draws in gray), with each epoch displaced along its scan direction by the measured offset ($\pm1\sigma$ bars).}
\label{fig:starA}
\end{figure*}

The fitted parameters of the orbit are the period $P$, the time of transit $T_\mathrm{c}$, $\sqrt{e}\cos\omega_\star$ and $\sqrt{e}\sin\omega_\star$, the semi-major axis $a_\star$ of the orbit of \GB{} around the barycenter, $\cos i$, and the position angle of the ascending node $\Omega$. The transits alone constrain $R_\mathrm{Bb}/R_B$ and the two quadratic limb-darkening coefficients, for which we assumed Gaussian priors from \texttt{LDTk} \citep{Parviainen2015}. Further, we sampled $R_\mathrm{B}$ and $M_\mathrm{B}$ from Gaussians corresponding to the values and uncertainties derived in Section \ref{sec:star}.
Lastly, we also fitted a jitter term for each data set and a simple first order polynomial for each transit. We sampled the posterior with \texttt{emcee} \citep{ForemanMackey2013}. Table~\ref{tab:fit} lists the results, and Fig.~\ref{fig:starA} shows the data together with the best fit models. We find that \GBb{} has a radius of $0.98 \pm 0.06\,\Rjup$, a mass of $51.1 \pm 3.1\,\Mjup$ and an orbital inclination of $i = 89.81^{+0.11}_{-0.08}$\,deg. The orbit is mildly eccentric, with $e = 0.12 \pm 0.06$ and $\omega_\star = 112^{+27}_{-18}$\,deg, placing the transit close to periastron. This eccentricity is constrained mostly by the transit duration and the stellar density.

\begin{table}[!t]
\caption{\label{tab:fit}Priors and posterior values (median and 68\,\% interval) of the joint fit of \GBb.}
\centering
\footnotesize
\setlength{\tabcolsep}{4pt}
\renewcommand{\arraystretch}{1.2}
\begin{tabular}{lcc}
\hline\hline
Parameter & Prior & Value \\
\hline
\multicolumn{3}{l}{\textit{Fitted parameters}} \\
$P$ (d) & $\mathcal{U}(60, 90)$ & $74.15595 \pm 0.00017$ \\
$T_\mathrm{c}$ (BJD$_\mathrm{TDB} - 2459677$) & uniform & $0.12401 \pm 0.00114$ \\
$e$$^{a}$ & $\mathcal{U}(0, 0.95)$ & $0.122 \pm 0.059$ \\
$\omega_\star$ (deg)$^{a}$ & $\mathcal{U}(0, 360)$ & $112^{+27}_{-18}$ \\
$i$ (deg)$^{b}$ & $\mathcal{U}(-1, 1)$ & $89.81^{+0.11}_{-0.08}$ \\
$\Omega$ (deg) & $\mathcal{U}(0, 360)$ & $0.8 \pm 3.2$ \\
$a_0$ (mas)$^{c}$ & uniform, $> 0$ & $0.1789 \pm 0.0089$ \\
$R_\mathrm{Bb}/R_B$$^{d}$ & $\mathcal{U}(0.05, 0.3)$ & $0.1593^{+0.0032}_{-0.0027}$ \\
$M_\mathrm{B}$ ($\Msun$) & $\mathcal{N}(0.694, 0.035)$ & $0.701 \pm 0.035$ \\
$R_\mathrm{B}$ ($\Rsun$) & $\mathcal{N}(0.653, 0.033)$ & $0.631 \pm 0.031$ \\
$u_1$ & $\mathcal{N}(0.467, 0.043)$ & $0.476 \pm 0.041$ \\
$u_2$ & $\mathcal{N}(0.176, 0.077)$ & $0.186 \pm 0.073$ \\
\multicolumn{3}{l}{\textit{Derived parameters}} \\
$M_\mathrm{Bb}$ ($\Mjup$) & & $51.1 \pm 3.1$ \\
$R_\mathrm{Bb}$ ($\Rjup$)$^{d}$ & & $0.98 \pm 0.06$ \\
$K$ (\kms) & & $3.03 \pm 0.15$ \\
$a$ (au) & & $0.3138^{+0.0050}_{-0.0052}$ \\
$a/R_\star$ & & $106.9^{+5.7}_{-5.3}$ \\
$b$ & & $0.32^{+0.14}_{-0.19}$ \\
$T_{14}$ (h) & & $5.26^{+0.11}_{-0.09}$ \\
$\rho_\mathrm{Bb}$ (g\,cm$^{-3}$) & & $68^{+13}_{-11}$ \\
$\log g_\mathrm{Bb}$ (cgs) & & $5.12 \pm 0.06$ \\
$T_\mathrm{eq}$ (K) & & $294 \pm 6$ \\
\hline
\end{tabular}
\tablefoot{$\mathcal{U}(x_1, x_2)$ and $\mathcal{N}(\mu, \sigma)$ denote uniform and normal priors. $^{(a)}$ Sampled as $\sqrt{e}\cos\omega_\star$ and $\sqrt{e}\sin\omega_\star$ with uniform priors and $e < 0.95$. $^{(b)}$ Uniform in $\cos i$; $i$ folded to $i \le 90^\circ$. $^{(c)}$ Sampled as the semi-major axis of \GB{} in au (bias-corrected parallax, Table~\ref{tab:stars}).}
\end{table}

\section{A weakly irradiated benchmark brown dwarf}
\label{sec:bd}

At 0.31\,au from a K dwarf of 0.12\,$L_\odot$, \GBb{} receives $1.25 \pm 0.11$ times the insolation of the Earth ($T_\mathrm{eq} = 294 \pm 6$\,K). Only four of 72 transiting BDs \citep{Hewitt2026} receive less flux, two below the 23\,$\Mjup$ transition and two above 64\,$\Mjup$, so \GBb{} is the least irradiated transiting BD between 23 and 64\,$\Mjup$. Its internal flux ($T_\mathrm{eff} \approx 1300$\,K) exceeds the irradiation by a factor of $\sim$400, and tidal heating is negligible \citep{Ferreira2026, Hewitt2026}, so its radius should reflect its cooling history alone.

\begin{figure}
\centering
\includegraphics[width=0.84\columnwidth]{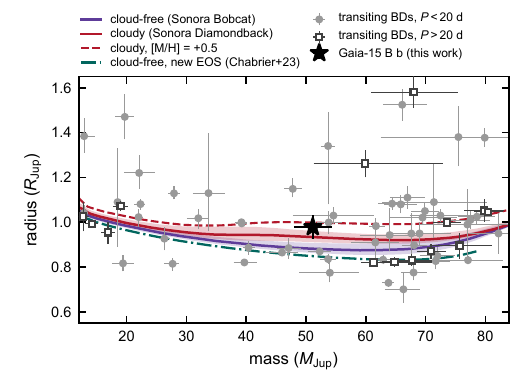}
\caption{Mass--radius diagram of the transiting BDs of \citet[][uncertainties below 25\,\%; open squares: $P > 20$\,d]{Hewitt2026}, with \GBb{} as a black star. Three young or strongly irradiated BDs above 1.65\,$\Rjup$ lie outside the plotted range. Lines show models with solar metallicity at 1.4\,Gyr: the cloud-free Sonora Bobcat \citep{Marley2021} and \citet{Chabrier2023} models (dash-dotted; new H/He equation of state) and the cloudy Sonora Diamondback models \citep{Morley2024}. Bands show 1.0--1.8\,Gyr, and the dashed line the Diamondback models with $[\mathrm{M/H}] = +0.5$.}
\label{fig:mr}
\end{figure}

At 1.4\,Gyr, cloud-free evolution models with solar metallicity \citep{Baraffe2003, Phillips2020, Marley2021, Chabrier2023} predict 0.85--0.88\,$\Rjup$, 1.4--2.0$\sigma$ below the measured radius. They match the measured radius within 1$\sigma$ only at ages below 0.5--0.8\,Gyr, 1.3--2.1$\sigma$ younger than the gyrochronological age (Fig.~\ref{fig:mr}). The Sonora Diamondback models \citep{Morley2024}, which include the clouds expected near the L/T transition, predict $0.93^{+0.03}_{-0.02}\,\Rjup$, agreeing with our measurement within 1$\sigma$. At $[\mathrm{M/H}]$\,=\,$+0.5$, the cloudy models reach 1.00\,$\Rjup$, but the cloud-free ones only 0.90\,$\Rjup$. The radius of \GBb{} thus favors clouds, possibly combined with a metallicity above that of its near-Solar-metallicity host stars ($[\mathrm{Fe/H}] = +0.08 \pm 0.10$), and makes \GBb{} a clean benchmark for the radius excess of transiting BDs \citep{Hewitt2026}.

\section{The single transit of Gaia-15\,A}
\label{sec:starB}

We observed a single 4.1\,ppt, 5.6-hour long transit in the TESS-SPOC photometry of \GA{} at BJD $\sim2459688.49$. The same event is clearly visible in our deblended TGLC light curve of \GA, with a marginally larger depth of $4.5 \pm 0.4$\,ppt. Assuming the stellar parameters of \GA{} (see Section \ref{sec:star}) results in a radius of $R_\mathrm{Ab} = 5.9 \pm 0.4\,\Rearth$, placing the transiting object well into the planetary domain.

Centroid shifts and difference images (see Section \ref{sec:tess}) clearly locate the event on the brighter star. The remaining false-positive scenarios are discussed in  Appendix~\ref{app:vetting}. The short ingress limits a diluted eclipse to a source at most 3.2\,mag fainter than \GA{} \citep{Vanderburg2019}, which Gaia would resolve beyond $\sim$0.5$''$, and the constant Gaia RVs exclude an eclipsing stellar companion of \GA{} and limit the transiting object to $< 11\,\Mjup$. With \texttt{TRICERATOPS} \citep{Giacalone2021}, we find a false-positive probability (FPP) of 0.02, just above the threshold of 0.015 required for validation. \GAb{} is therefore a likely planet.

With a single transit, the period of \GAb{} can only be loosely constrained from the transit shape. Also, the TESS observing window excludes nearly all periods below 15\,d and excludes a fraction of possible periods up to 750\,d (Fig.~\ref{fig:starB}b).
Assuming a circular orbit and accounting for the drop of transit probability for long periods, we find $P = 42.6^{+21}_{-8}$\,d (the 95\,\% confidence interval spans 28--116\,d). With $T_\mathrm{eq} \approx 500$\,K, \GAb{} is likely a warm sub-Saturn and an interesting planet to study in the context of planet formation and the transition from slow to runaway gas accretion \citep{Thomas2025b}.

\section{A wide binary pair with misaligned companions}
\label{sec:pair}

\GA{} and \GB{} are 45.54$''$, or 5208\,au, apart in projection. Their DR4 parallaxes agree within $0.7\sigma$ and their relative velocity on the sky ($0.392 \pm 0.004$\,\kms) is only 74\,\% of the circular velocity at the projected separation. The probability that they are a chance alignment is of order $10^{-4}$ ($\mathcal{R} = 7 \times 10^{-5}$; \citealt{ElBadry2021}). We fitted the wide orbit with \texttt{LOFTI-Gaia} \citep{Pearce2020} using the DR4 relative astrometry, finding $a = 5610^{+3320}_{-1310}$\,au and $i = 135^{+14}_{-9}$\,deg. The orbit is clearly not edge-on, as the relative motion of the two stars is nearly perpendicular to their separation vector. 

As astrometry gives the ascending node of \GBb, we can compute the mutual inclination between its orbit and the wide binary. The two orbits are misaligned by $72^{+11}_{-14}$\,deg ($> 49^\circ$ at 95\,\% confidence). Since the sign of the line-of-sight separation of the stars is unknown, we cannot tell a prograde from a retrograde configuration. For \GAb, the ascending node is unknown, but any edge-on orbit must be inclined by at least 27$^\circ$ (95\,\%) to the wide orbit. Both companions are therefore misaligned with the binary, as is common beyond $\sim$700\,au \citep{Christian2022}. With a periastron distance of about 4600\,au, neither star can drive von Zeipel--Lidov--Kozai cycles of the other's companion, since general relativistic precession is more than $10^5$ times faster, so the orbit of \GBb{} was probably not shaped by \GA{} at its present separation.
%
\section{Summary}
\label{sec:summary}
We present Gaia-15, a wide binary (5200\,au) in which the secondary hosts a transiting brown dwarf and the primary a transiting sub-Saturn candidate. The BD, \GBb{} ($51.1 \pm 3.1\,\Mjup$, $0.98 \pm 0.06\,\Rjup$, $P = 74.16$\,d), was identified from Gaia DR4 epoch astrometry and found to transit in archival TESS data, making it one of only a handful of mildly irradiated brown dwarfs with measured masses and radii. A first comparison to BD evolution models suggests a radius larger than predicted by cloud-free Solar-metallicity models for the system's estimated age of $1.4 \pm 0.4$\,Gyr. The planet candidate, \GAb, is a $5.9 \pm 0.4\,\Rearth$ sub-Saturn seen to transit only once. We constrain its period to $42.6^{+21}_{-8}$ days, which makes it a warm planet of high interest for further characterisation. The orbits of both companions are misaligned with the orbit of the binary. 
\citep{GaiaDR4Segransan2026} reported that brown-dwarf companions are found mostly around solar-metallicity stars, while giant planets around metal-rich stars, which points to different formation channels. At 54$\Mjup$, the companion lies well above the brown-dwarf desert floor (15–35 $\Mjup$), where the two populations may overlap. This target therefore most likely belongs to the stellar-like formation channel.
This is the only known binary system where one star hosts a transiting brown dwarf and the other a transiting planet candidate. 

\begin{acknowledgements}
The contribution of L.T. was funded with a grant from the
Foundation for the University of Geneva. This work has made use of data from the European Space Agency (ESA) mission Gaia (\url{https://www.cosmos.esa.int/gaia}), processed by the Gaia Data Processing and Analysis Consortium (DPAC, \url{https://www.cosmos.esa.int/web/gaia/dpac/consortium}). Funding for the DPAC has been provided by national institutions, in particular the institutions participating in the Gaia Multilateral Agreement. Funding for the TESS mission is provided by NASA's Science Mission Directorate. This paper includes data collected by the TESS mission, which are publicly available from the Mikulski Archive for Space Telescopes (MAST). This research has made use of the exoplanet.eu database, SIMBAD, and VizieR. We used Claude Opus 5.5 (Anthropic), through Claude Code, to assist with code development for the initial search for transits in TESS data of astrometric Gaia candidates. All AI input was carefully verified by the authors.
\end{acknowledgements}

\bibliographystyle{aa}
\bibliography{letter}

\begin{appendix}
\onecolumn
\nolinenumbers

\section{Stellar characterisation}
\label{app:stars}

\subsection{SED and isochrone modelling}
To derive stellar parameters, we collected archival measurements of our targets. For both stars, we used the Gaia DR3 $G$, $G_\mathrm{BP}$, and $G_\mathrm{RP}$ magnitudes, the APASS $B$, $V$, $g'$, $r'$, and $i'$, the 2MASS $J$, $H$, and $K_s$, and the AllWISE W1 and W2 magnitudes, and for \GA{} also the Tycho-2 $B_T$ and $V_T$ magnitudes. We assumed systematic uncertainties of 0.02\,mag in the optical to account for spot variability, and 0.015\,mag in the infrared. Distances follow from the Gaia DR4 parallaxes after subtracting the catalog's tentative parallax bias \citep{Hernandez2026} (Table~\ref{tab:stars}). \GB{} has two low-resolution LAMOST spectra and \GA{} one medium-resolution spectrum \citep{Cui2012, Luo2015}.

We derived the parameters of both stars using SED and isochrone fitting. The effective temperatures, radii, and luminosities come from SED fits with \texttt{ARIADNE} \citep{Vines2022}, which fits the photometry with four grids of model atmospheres (PHOENIX, BT-Settl, Kurucz, and Castelli \& Kurucz) and averages them by Bayesian model averaging. In this process, we used the distance from the parallax and an extinction $A_V \le 0.067$\,mag. The stellar masses come from fits of MIST isochrones \citep{Choi2016} to the $G$, $G_\mathrm{BP}$, $G_\mathrm{RP}$, $J$, $H$, $K_s$, W1, and W2 magnitudes and the parallax, using the \texttt{isochrones} package \citep{Morton2015} and \texttt{emcee}. The free parameters are evolutionary phase, age, initial metallicity, distance, and extinction of the star, and we imposed a Gaussian prior on the metallicity from the spectrum of \GA, as well as a uniform prior 0--0.1\,mag on the extinction. 

The medium-resolution LAMOST spectrum of \GA{} processed with the LAMOST stellar parameter pipeline \citep{Luo2015} gives $[\mathrm{Fe/H}]$=+0.08. The neural-network parametrization of the Gaia DR4 RVS spectra \citep[GSP-Spec ANN;][]{RecioBlanco2023} measures solar metallicity for both stars, $[\mathrm{M/H}]$=0.00$\pm$0.01 for \GA{} and $0.00^{+0.02}_{-0.04}$ for \GB{}, with clean quality flags and in agreement with the LAMOST value. We thus adopt the LAMOST value of $[\mathrm{Fe/H}]$=+0.08$\pm$0.10 for both stars, which are expected to have formed together. We added the systematic floors of \citet{Tayar2022} in quadrature (2.4\,\% in $T_\mathrm{eff}$, 2\,\% in $L$, 4.2\,\% in $R$, and 5\,\% in $M$). Both stars lie on the empirical Gaia main sequence of nearby single stars, which excludes companions that contribute more than $\sim$20\,\% of their light.
\begin{table}[h]
\caption{\label{tab:stars}Stellar parameters of \GA{} and \GB.}
\centering
\begin{tabular}{lccc}
\hline\hline
Parameter & \GA{} & \GB{} & Ref. \\
\hline
TIC & 339573918 & 339573920 & 1 \\
Gaia DR4 & 3727589231297376128 & 3727609748355971584 & 2 \\
$\alpha$, $\delta$ (ICRS, J2017.5) & 13:56:20.31, +11:48:04.1 & 13:56:22.77, +11:47:36.4 & 2 \\
$G$, $G_\mathrm{BP}-G_\mathrm{RP}$ (mag) & 10.703, 0.975 & 12.667, 1.625 & 2 \\
$V$ (mag) & $10.892 \pm 0.044$ & $13.214 \pm 0.048$ & 3 \\
$K_s$ (mag) & $9.053 \pm 0.019$ & $10.001 \pm 0.023$ & 4 \\
$T$ (mag) & 10.184 & 11.868 & 1 \\
$\varpi$ (mas)$^a$ & $8.7390 \pm 0.0087$ & $8.7480 \pm 0.0088$ & 2 \\
$T_\mathrm{eff}$ (K) & $5390 \pm 139$ & $4220 \pm 114$ & 5 \\
$\log g$ (cgs) & $4.551 \pm 0.045$ & $4.650 \pm 0.050$ & 5 \\
$[\mathrm{Fe/H}]$ (dex)$^b$ & $+0.08 \pm 0.10$ & $+0.08 \pm 0.10$ & 5 \\
$R_\star$ ($\Rsun$) & $0.847 \pm 0.037$ & $0.653 \pm 0.033$ & 5 \\
$M_\star$ ($\Msun$) & $0.930 \pm 0.051$ & $0.694 \pm 0.035$ & 5 \\
$L_\star$ ($L_\odot$) & $0.542 \pm 0.023$ & $0.122 \pm 0.010$ & 5 \\
$P_\mathrm{rot}$ (d) & $13.5 \pm 0.6$ & ... & 2, 5 \\
Age (Gyr) & \multicolumn{2}{c}{$1.4 \pm 0.4$ (gyrochronology of \GA)} & 5 \\
Distance (pc) & $114.43 \pm 0.17$ & $114.31 \pm 0.17$ & 5 \\
\hline
\end{tabular}
\tablefoot{Uncertainties include the systematic floors of \citet{Tayar2022}. $^{(a)}$ DR4 parallax minus the catalog's tentative parallax bias. $^{(b)}$ From the LAMOST medium-resolution spectrum of \GA, adopted for both stars.}
\tablebib{(1)~TIC v8.2; (2)~Gaia DR4 \citep{GaiaDR4Brown2026}; (3)~APASS DR9; (4)~2MASS; (5)~this work.}
\end{table}
\subsection{Age estimation}
\begin{figure*}[h]
\centering
\includegraphics[width=\textwidth]{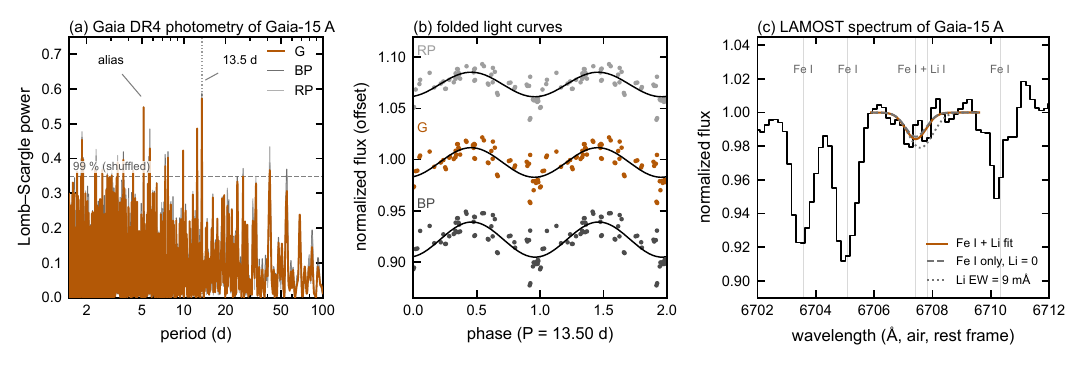}
\caption{Age indicators of \GA. (a): Lomb--Scargle periodograms of the Gaia DR4 epoch photometry in G (orange), BP, and RP (gray). The dashed line marks the 99th percentile of the highest peak in 300 light curves with shuffled epochs. (b): Gaia light curves folded at 13.50\,d, with the best-fitting sinusoids. (c): LAMOST medium-resolution spectrum around the Li\,\textsc{i} 6708\,\AA\ doublet, with the fit of the Fe\,\textsc{i} + Li\,\textsc{i} blend (orange), the expected Fe\,\textsc{i} line alone (dashed), and Fe\,\textsc{i} with Li at the 95\,\% upper limit of the equivalent width (dotted).}
\label{fig:ageB}
\end{figure*}

Gaia DR4 provides epoch photometry of \GA{} with 60, 57, and 56 measurements in $G$, $G_\mathrm{BP}$, and $G_\mathrm{RP}$ between 2014 and 2020. The DR4 pipeline for rotational modulation \citep{Distefano2023} finds periods of 13.50 and 13.13\,d in two segments of these data, with an amplitude of 0.034\,mag. To verify this, we computed Lomb--Scargle periodograms of the full light curves (Fig.~\ref{fig:ageB}a). In all three bands, the highest peak lies at 13.50\,d, with a power of 0.55--0.59, whereas 300 light curves with shuffled epochs reach at most 0.41 (below 0.35 in 99\,\% of the cases). The folded light curves (Fig.~\ref{fig:ageB}b) have semi-amplitudes of 17, 14, and 12\,ppt in $G_\mathrm{BP}$, $G$, and $G_\mathrm{RP}$, decreasing towards the red as expected for starspots. The second-highest peak, at 5.14\,d in all three bands and almost as high (power 0.54--0.55), is an alias of the 13.5-day signal with the 8.3-day peak of the spectral window of the Gaia sampling. A period of 5.1\,d, however, would imply an age of $\sim$0.3\,Gyr, at which G9 dwarfs retain strong lithium (a median EW of 74\,m\AA\ in NGC~3532 at 0.37\,Gyr; \citealt{Jeffries2023}), which \GA{} does not show (see below). We therefore adopt $P_\mathrm{rot} = 13.5 \pm 0.6$\,d, where the uncertainty covers the difference between the two segments and $\sim$5\,\% for differential rotation. The TESS data cannot identify this period, since it is close to the 13.7-day orbit of the spacecraft, at which the TESS light curves of both stars show strong systematics.
With \texttt{gyro-interp} \citep{Bouma2023}, which interpolates between the rotation sequences of open clusters up to 4\,Gyr, including the epoch of stalled spin-down \citep{Curtis2020}, this period and the $T_\mathrm{eff}$ of \GA{} give $1.38 \pm 0.12$\,Gyr. The older empirical relations of \citet{Mamajek2008} and \citet{Angus2015} give 0.9--1.1\,Gyr for $(B-V)_0$=0.79--0.82. Our isochrone fit with a common age for both stars gives $1.9^{+1.7}_{-1.1}$\,Gyr. We adopt $1.4 \pm 0.4$\,Gyr, with a systematic uncertainty of 0.4\,Gyr that covers the spread between these calibrations. 

LAMOST observed \GA{} once, on 2023 June 4, with its medium-resolution spectrograph. At this resolution, the Li\,\textsc{i} doublet at 6707.8\,\AA\ blends with Fe\,\textsc{i} 6707.43\,\AA, 0.4\,\AA\ away (Fig.~\ref{fig:ageB}c). We shifted the spectrum to the rest frame with the LAMOST RV and fitted the blend with two Gaussians at the positions of the two lines, with the width fixed to that of the clean Fe\,\textsc{i} lines at 6703.57 and 6705.10\,\AA\ (FWHM 0.84\,\AA, as expected for $R \approx 7500$) and a linear continuum. The equivalent width of the blend is $14.1 \pm 4.0$\,m\AA. 
We estimated the contribution of that Fe\,\textsc{i} 6707.43\,\AA\ line \citep{Soderblom1993} and subtracted it from the blended measurement. This leaves $1.3 \pm 4.0$\,m\AA\ for Li, corresponding to $\mathrm{EW(Li)} < 9$\,m\AA\ (95\,\% confidence). For comparison, 23 of the 28 dwarfs with $5250 < T_\mathrm{eff} < 5530$\,K in the Hyades and Praesepe (0.65--0.75\,Gyr) have $\mathrm{EW(Li)} > 8$\,m\AA, with a median of 28\,m\AA\ \citep{Cummings2017}, whereas about 40\,\% of the members of 1--2\,Gyr clusters with similar $T_\mathrm{eff}$ in the Gaia-ESO survey are below this value \citep{Jeffries2023}. The absence of lithium therefore makes ages below $\sim$0.7\,Gyr unlikely, but it cannot distinguish 1.4\,Gyr from older ages.

\section{Photometry and Vetting}
\label{app:vetting}

\subsection{Deblended photometry}
For the deblending of the light curves, we ran \texttt{TGLC} version 0.8.1 \citep{Han2023} on TESSCut cutouts of both sectors. TGLC fits an effective PSF to every cadence of the cutout, using the positions and fluxes of all Gaia DR3 sources, then estimates the flux of the neighbouring stars from their catalogue magnitudes and finally removes it from the target flux measurement. For our pair, the catalog flux ratio in the TESS band, $F_\mathrm{A}/F_\mathrm{B} = 4.72$, agrees with the SED fits (4.74) and also with the ratio of the PSF amplitudes fitted by TGLC (4.69 in Sector 50; 4.35 in Sector 23). 
TGLC provides both PSF fluxes as well as fluxes measured by aperture photometry. The PSF flux of \GB{} shows less scatter (1.5\,ppt per hour) compared to the aperture flux (4.1\,ppt per hour) and we thus used PSF flux for further analyses. For \GA, the brighter source, the $3 \times 3$-pixel aperture flux is 2.4 times less noisy than the PSF flux, and we thus used the aperture flux in the following.
In both cases, we used the raw fluxes, since TGLC's detrending does not mask transits. We also removed datapoints flagged in TESSCut and points with failed PSF fits (85 in Sector 23 and 675 in Sector 50).

\begin{figure*}[h]
\centering
\includegraphics[width=\textwidth]{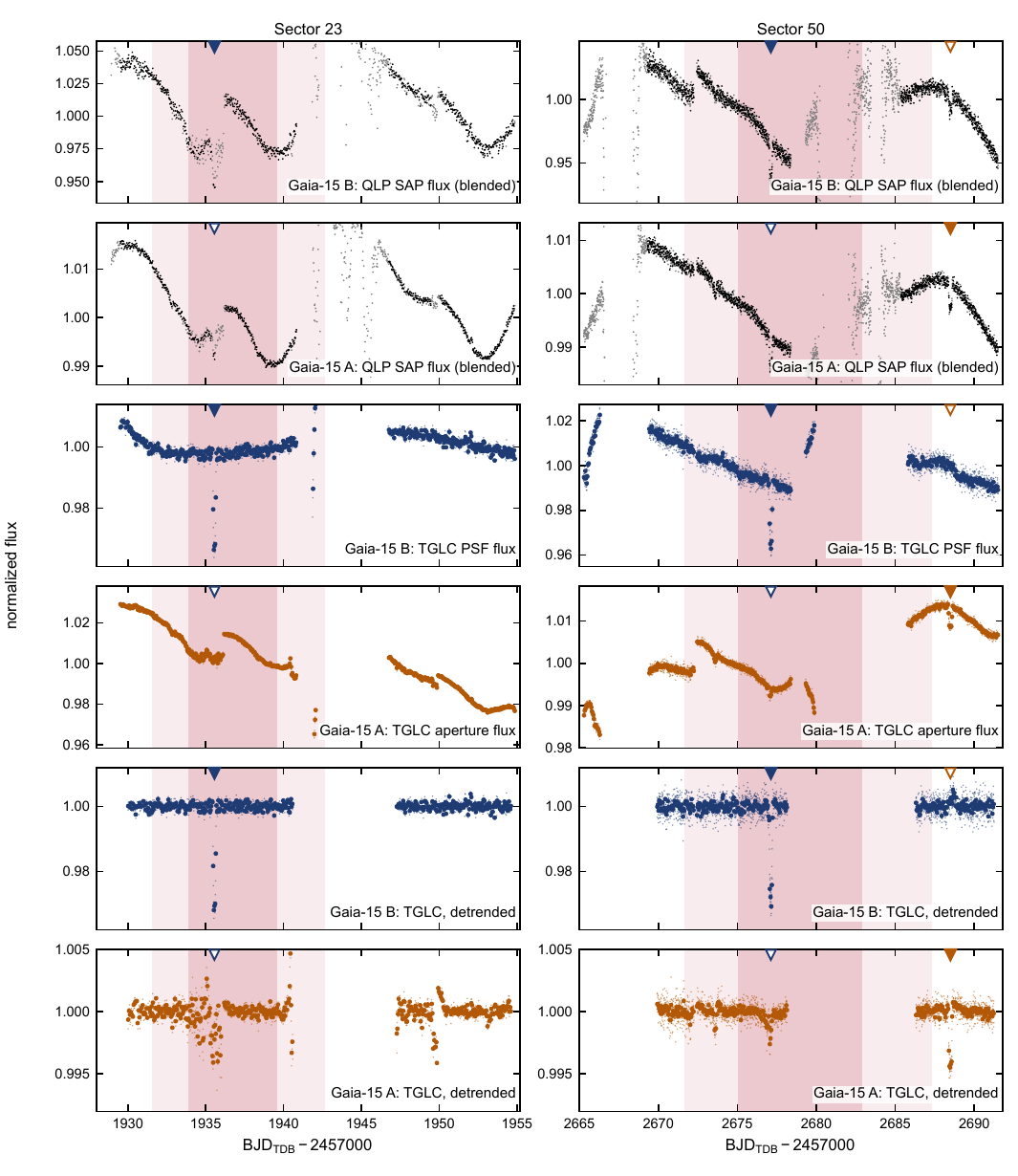}
\caption{TESS light curves of \GB{} and \GA{} in Sectors 23 (left) and 50 (right). The rows show, in pairs with \GB{} above \GA, the blended QLP flux (black: unflagged cadences, gray: flagged cadences), the deblended TGLC flux (PSF flux for \GB, aperture flux for \GA), and the TGLC flux detrended with a 1-day running median, with the transits masked and the edges of each data segment trimmed. The red shading shows the 68\,\% (dark) and 95\,\% (light) intervals of the transit time of \GBb{} predicted by the Gaia DR4 astrometry and RVS RVs alone. Filled triangles mark the transits of the star in each row, and open triangles the transits of the other star.}
\label{fig:fulllc}
\end{figure*}

Figure~\ref{fig:fulllc} compares the blended QLP light curves with the TGLC light curves of both stars. The TGLC light curves separate the stars well. The transit of \GB{} leaves a shallow dip of $2.1 \pm 0.5$\,ppt in the aperture flux of \GA. This is because the light of \GB{} falling into \GA's aperture is subtracted at a constant flux, and thus the subtraction is inaccurate at the time of transit. The PSF flux of \GA{} is free of this effect ($-0.2 \pm 0.4$\,ppt at the time of transit). Similarly, the transit of \GA{} leaves no trace in the PSF flux of \GB{} ($-1.4 \pm 0.8$\,ppt at the time of transit). Fitting the fluxes of the neighbors as free parameters did not change the inferred transit depths. 

We computed three estimates of the transit depth of \GBb{} independent of TGLC to check consistency. (1) we computed the flux lost during transit from the difference image, summing over the pixels around \GB{} and dividing by \GB's catalog share of the total flux; (2) we used the SPOC aperture flux of Sector 23, corrected for crowding; (3) we used the QLP light curve corrected for dilution based on the Tess Input Catalogue. These estimates produce depths that are between 3\,\% and 8\,\% different from the depth of the joint fit, and we therefore add a systematic uncertainty of $\pm$5\,\% to the transit depth ($\pm$2.5\,\% in $R_\mathrm{Bb}/R_B$) to the statistical uncertainty (Table~\ref{tab:fit}) when comparing our results to the evolution models (Sect.~\ref{sec:bd}).

During the Sector 23 transit of \GBb{} SPOC flagged the cadences between TBJD 1935.24 and 1936.12 for manual exclusion (quality bit 7), and a momentum dump follows at TBJD 1936.16. We recovered it in the TGLC photometry, in the SPOC simple aperture flux (2206 to 2160\,e$^-$\,s$^{-1}$), and in the QLP light curve of \GB, which keeps these cadences (four of the ten in transit unflagged; Fig.~\ref{fig:fulllc}). The spacecraft pointing (MOM\_CENTR, POS\_CORR) is quiet, the flux of \GA{} and the background are flat, and the centroid of \GA{} moves by +6 millipixels, with the sign expected when \GB{} fades. The depth ratio of the two transits on \GB{} is $1.07 \pm 0.05$, consistent with them being created by the same object.

\subsection{Difference images and centroids} 
\begin{figure*}[h]
\centering
\includegraphics[width=0.85\textwidth]{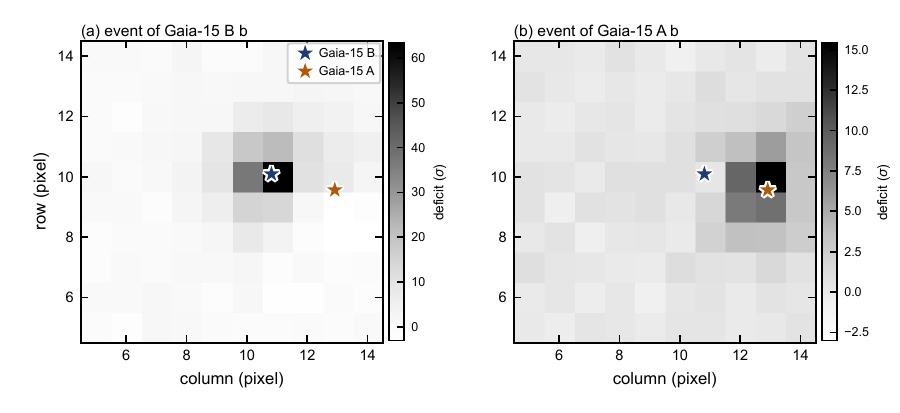}
\caption{Difference images of the transits of \GBb{} (a) and \GAb{} (b) in the TESSCut cutout of Sector 50: the in-transit flux deficit of each pixel in units of its noise, with the Gaia positions of \GB{} (blue) and \GA{} (orange).}
\label{fig:vetting}
\end{figure*}

To further validate our assignment of the Sector 50 events to different stars, we created pixel-level light curves capturing the flux from one day before to one day after the transit. We located the sources of both Sector 50 events in a $21 \times 21$-pixel TESSCut cutout of the full-frame images. We then fitted the out-of-transit flux with a straight line, subtracted it and then compared the mean out-of-transit flux to the mean flux of the central 80\,\% of the transit (this avoids in/egress effects) in each pixel. The corresponding difference images, divided by the per-pixel noise from the scatter of single out-of-transit cadences, show where the light is lost (Fig.~\ref{fig:vetting}). 

Following the difference-image centroiding of the Kepler pipeline \citep{Bryson2013}, we then fitted a single PSF with free position and amplitude to each difference image, weighting the pixels by their noise. 
We modeled the PSF assuming a 2D Gaussian with a width of 0.57 pixels, which we obtained from a fit of the out-of-transit image with all Gaia stars brighter than $G = 19$ within 3$'$. This identifies the location of the transit events. This fit places the source of the deep transit at 3.3$''$ (0.16 pixels) from \GB{} and 45$''$ (2.2 pixels) from \GA, and the source of the shallow event lies 4.9$''$ from \GA{} and 42$''$ from \GB. The flux-weighted centroids agree with this assessment. In a circular aperture with a radius of 2.5 pixels around \GB, \GA{} supplies 83\,\% of the light, so that the centroid lies 1.6 pixels from \GB{} towards \GA. A dip on \GB{} must therefore move the centroid towards \GA, and a dip on \GA{} must move it towards \GB. During the deep event, the centroid moved by $(+0.007, -0.005)$ pixels in column and row, within about 20$^\circ$ of the direction predicted for a dip on \GB{} and nearly opposite to the direction predicted for a dip on \GA. 

\subsection{The transit on \GAb} 
In the TESS-SPOC pipeline aperture of \GA{} (12 pixels), \GA{} contributes 97.2\,\% and \GB{} 2.8\,\% of the light. The in-transit centroid shift, $(+0.0001 \pm 0.0008, +0.0002 \pm 0.0022\,\mathrm{pixels})$ agrees with the shift predicted for a dip on \GA{} within 0.2$\sigma$. If the transit took place on \GB{}, the flux ratio of the two stars would necessitate a deep, 14.6\,\% drop, which is firmly excluded. 
Every other Gaia source within 2$'$ has $G \ge 18.3$ and could cause at most a 0.9\,ppt transit. Thus, the transit cannot stem from any other Gaia-resolved source in the vicinity. Additionally, the 28 Gaia DR4 RVs of \GA{} (median uncertainty 0.94\,\kms) are constant. For a circular orbit whose phase is fixed by the transit time, and marginalized over the period posterior (see below), they limit the semi-amplitude to $K < 673$\,m\,s$^{-1}$ (95\,\% confidence), and the astrometry excludes companions above 21\,$\Mjup$.

\begin{figure*}[h]
\centering
\includegraphics[width=\textwidth]{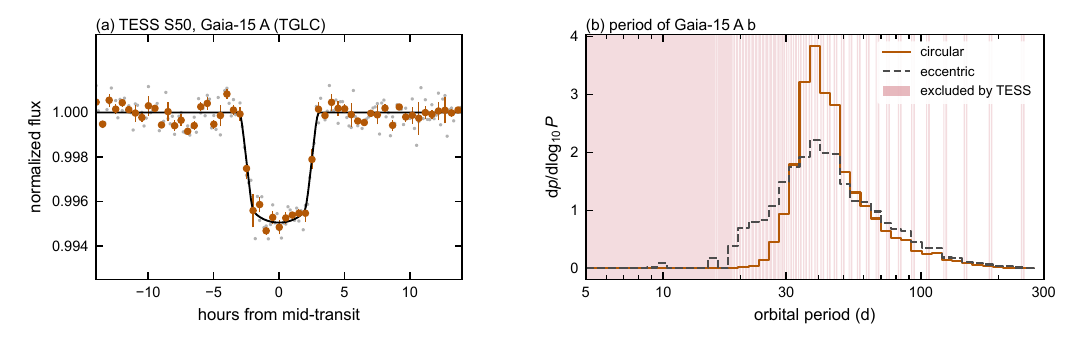}
\caption{Single transit of \GAb. (a): TGLC aperture flux of \GA{} with 30-minute bins and the best-fitting transit model (black). (b): Period posterior of \GAb{} for circular (solid) and eccentric (dashed) orbits. Red bands mark the periods at which TESS would have detected a second transit.}
\label{fig:starB}
\end{figure*}

To constrain the period of \GAb{}, we simulated how TESS data would look given a range of periods from 1\,d to 3000\,d. To do so, we injected the best-fit transit model of the candidate into the SPOC 120\,s, QLP, and TGLC data of Sector 23 and the TESS-SPOC and TGLC data of Sector 50. An injected transit counts as detected if its signal-to-noise ratio exceeds the highest BLS noise peak of the same light curve. Each period that would place a second transit at an epoch where we would have detected it is ruled out. From this exercise, we exclude all periods below 5\,d, 99\,\% of those at 5--15\,d, 46\,\% at 30--40\,d, and 20\,\% at 60--100\,d (Fig.~\ref{fig:starB}b). Finally, we attempted to validate the transit statistically with \texttt{TRICERATOPS}. We ran the tool on the TESS-SPOC Sector 50 light curve, together with the 12-pixel aperture from which the TESS-SPOC pipeline extracted it, which sets the flux contribution of each nearby star. We assumed periods of $P = 30$, 38.5, 60, and 100\,days (16 runs). Without a contrast curve, a planet around an unresolved companion dominates the false-positive probability, and the nearby false-positive probability is $\le 1.1 \times 10^{-4}$ in every run.
%

\begin{table}
\caption{\label{tab:starB}Single transit of \GAb{} in the TESS-SPOC light curve of Sector 50.}
\centering
\footnotesize
\renewcommand{\arraystretch}{1.2}
\begin{tabular}{lc}
\hline\hline
Parameter & Value \\
\hline
$T_\mathrm{c}$ (BJD$_\mathrm{TDB} - 2459688$) & $0.4872 \pm 0.0022$ \\
$R_\mathrm{Ab}/R_A$ & $0.0637^{+0.0033}_{-0.0023}$ \\
Depth (ppt) & $4.06^{+0.44}_{-0.29}$ \\
$b$ & $0.44^{+0.26}_{-0.29}$ \\
$T_{14}$ (h) & $5.64^{+0.21}_{-0.16}$ \\
$R_\mathrm{Ab}$ ($R_\oplus$)$^{a}$ & $5.9 \pm 0.4$ \\
$P$, circular (d)$^{b}$ & $42.6^{+21}_{-8}$ (28--116) \\
$P$, eccentric (d)$^{b,c}$ & $42^{+29}_{-14}$ (20--130) \\
$T_\mathrm{eq}$ (K)$^{d}$ & $495^{+48}_{-63}$ \\
$M_\mathrm{Ab}$ ($\Mjup$)$^{e}$ & $< 11.1$ \\
FPP$^{f}$ & 0.02 \\
\hline
\end{tabular}
\tablefoot{$^{(a)}$ With $R_\mathrm{A}$ from Table~\ref{tab:stars}. $^{(b)}$ From the transit shape with the stellar density of Table~\ref{tab:stars} ($1.53 \pm 0.22\,\rho_\odot$), weighted by the geometric transit probability, the probability that a transit falls within the observing baseline, and the TESS window (Appendix~\ref{app:vetting}); 95\,\% intervals in parentheses. $^{(c)}$ With the eccentricity prior of \citet{Kipping2013}. $^{(d)}$ Circular orbit, zero albedo, full heat redistribution. $^{(e)}$ 95\,\% upper limit from the Gaia DR4 RVs of \GA{} at the median period. $^{(f)}$ False-positive probability from \texttt{TRICERATOPS}.}
\end{table}

\end{appendix}

\end{document}